\documentclass[aps,prb,twocolumn,nofootinbib,floatfix,longbibliography]{revtex4-2}

\usepackage{amsmath,amssymb,bm,mathtools}
\usepackage{graphicx}
\usepackage{booktabs}
\usepackage[hidelinks]{hyperref}
\usepackage{xcolor}

\newcommand{\vb}[1]{\mathbf{#1}}

\begin{document}
\makeatletter\immediate\write\@auxout{\string\citation{REVTEX42Control}}\immediate\write\@auxout{\string\citation{apsrev42Control}}\makeatother

\title{An average-atom formulation of angular-dependent potentials for random alloys}

\author{Joni Kaipainen}\email{joni.kaipainen@vtt.fi}\affiliation{
Integrated Computational Materials Engineering group, VTT Technical Research Centre of Finland Ltd., Tekniikantie 21, Espoo, 02150, Finland}
\author{Lassi Linnala}\affiliation{
Integrated Computational Materials Engineering group, VTT Technical Research Centre of Finland Ltd., Tekniikantie 21, Espoo, 02150, Finland}
\author{Anssi Laukkanen}\affiliation{
Integrated Computational Materials Engineering group, VTT Technical Research Centre of Finland Ltd., Tekniikantie 21, Espoo, 02150, Finland}
\author{Tatu Pinomaa}\affiliation{
Integrated Computational Materials Engineering group, VTT Technical Research Centre of Finland Ltd., Tekniikantie 21, Espoo, 02150, Finland}
\date{\today}

\begin{abstract}
    Average-atom interatomic potentials describe random substitutional alloys by effective host atoms, making configurationally averaged properties accessible without extensive sampling. We derive an average-atom formulation of angular-dependent potentials for independent site occupations at fixed atomic positions, describing average sites and real atoms within one model. The pair and angular energies are averaged exactly, including an additional pair interaction arising from occupation fluctuations. The nonlinear embedding energy is approximated by a parameter-free Gaussian-averaged embedding, evaluated in closed form for tabulated potentials. At the reference lattices of four W--Mo--Nb compositions, the resulting host differs from the fixed-position random-alloy reference means by at most 0.1~meV/atom in energy and about 0.3~GPa in the clamped-atom elastic constants, substantially improving upon mean-field embedding. After independent relaxations, we distinguish averaging errors from configuration-dependent relaxation effects, which produce property-dependent offsets reaching approximately 0.1~eV for vacancy formation energies and up to 17\% for individual elastic constants. At stacking faults, the homogeneous host relaxes collectively, whereas the local chemical environments of the random alloy distribute the onset of relaxation over a range of slip displacements. Real solutes embedded in the host provide efficient estimates of solute energies, misfit volumes and solute--fault interactions, enabling composition maps and high-throughput screening of alloy properties and strengthening inputs.
\end{abstract}

\maketitle

%==============================================================================
\section{Introduction}
%==============================================================================

Atomistic simulations of concentrated multicomponent random alloys face a sampling problem. Properties depend on the chemical configuration, and local quantities relevant to mechanical behavior, such as point-defect energies, solute energies and solute--defect interactions, can vary strongly between environments. Obtaining converged averages requires extensive sampling over sites and configurations. This is particularly demanding for solute--defect interactions, which involve differences between several defect calculations. Special quasirandom structures~\cite{Zunger1990_sqs} approximate selected correlation functions of a random alloy in a small periodic cell, but matching these correlations does not by itself ensure converged averages of local defect properties. 

The \textit{average-atom} (A-atom) formulation of Varvenne \textit{et al.}~\cite{Varvenne2016_aatom}, which builds on earlier averaged-potential constructions~\cite{Smith1989_NiCrFe,Najafabadi1991_alloy}, addresses this problem by averaging the interatomic \textit{parent potential} itself. For the embedded-atom method (EAM)~\cite{Daw1983_EAM,Daw1984_EAM,Finnis1984_FS}, the host atom functions are constructed from concentration-weighted averages, and the embedding energy is evaluated similarly at the mean electron density. This host atom then represents the alloy. The replacement of chemical disorder by an effective host is conceptually related to the virtual-crystal approximation used in electronic-structure calculations~\cite{Nordheim1931_vca}. The A-atom can also be combined with real constituent atoms, making average solute energies, misfit volumes and solute--defect interactions accessible through calculations in the host. A-atom potentials have been applied to thermodynamic properties~\cite{Nohring2016_aatom_thermodynamic}, lattice distortions~\cite{Nohring2019_distortions}, dislocations~\cite{Nohring2017_dislocation} and chemical short-range order~\cite{Zeller2025_local_order}. They can also provide inputs for solute-strengthening theories~\cite{Varvenne2016_fcc_hea,Varvenne2017_solute_strengthening,Maresca2020_bcc_hea}. 
 
Average-atom modeling has recently been extended to \textit{machine learning interatomic potentials}. Hodapp~\cite{Hodapp2025} derived exact configurational averages for potentials whose energy is linear in a set of fixed basis functions, so that averaging the basis functions averages the energy exactly, and constructed an exact average-atom equivariant tensor network potential. An exact average-atom construction has also recently been developed for the linear atomic cluster expansion (ACE)~\cite{Drautz2019_ace,ace_a-atom2026,Somani2026_ace_aatom_benchmark}. There, basis functions evaluated on the same neighbor require averages over joint occupations rather than products of their means~\cite{ace_a-atom2026}, the counterpart of the fluctuation contribution derived below for the angular terms. Neither construction contains a nonlinear embedding energy, so neither requires a closure of the kind introduced here.
These developments broaden the choice of parent potentials for effective-host calculations. Empirical potentials, such as the EAM, nevertheless remain useful where their accuracy is sufficient for the properties of interest and their low evaluation cost enables extensive composition surveys and defect calculations. Extending configurational averaging to established potentials with angular terms complements these recent developments, providing an averaged description with explicitly identified approximations.

\textit{Angular-dependent potentials} (ADP)~\cite{Mishin2005_ADP,Mishin2006_adp} provide a natural setting for this work. They extend EAM with dipole and quadrupole terms that describe angular contributions to bonding and have been commonly applied to body-centered-cubic metals and alloys~\cite{Mishin2006_adp,Starikov2022_FeCrH_adp,STARIKOV2026}, including the W--Mo--Nb parametrization~\cite{Starikov2024_WMoNb_adp} used here. The ADP angular energies are squares of sums over neighbors, and the average of a square exceeds the square of the average by the variance. Consequently, averaging the underlying functions alone evaluates the square of the average and omits the contribution of occupation fluctuations. An average-atom ADP therefore requires an explicit treatment of these angular contributions in addition to the nonlinear embedding energy. 

In this work, we derive the exact independent-occupation average of the pair and angular contributions of the ADP, including the pair interaction generated by occupation fluctuations, introduce a parameter-free Gaussian closure for the nonlinear embedding energy that improves on the mean-field treatment of EAM A-atom models~\cite{Varvenne2016_aatom}, and implement the resulting model, in which effective alloy hosts and real constituent atoms coexist, for bulk and defect calculations. The model is implemented as a LAMMPS~\cite{LAMMPS} pair style and compared to explicit random alloys described by the same parent potentials. Comparisons at common atomic positions assess the accuracy of the averaging, while independently relaxed calculations reveal the effects of configuration-dependent atomic relaxation. We demonstrate the practical use of real solutes in the host by mapping solute-strengthening inputs across the W--Mo--Nb composition triangle. We also show that Gaussian-averaged embedding reduces the sensitivity of EAM average-atom potentials to local structure in the embedding functions.

%==============================================================================
\section{Theory}
\label{sec:theory}
%==============================================================================

\subsection{The angular-dependent potential}

In the ADP~\cite{Mishin2005_ADP}, the energy of a configuration of atoms $i$ with species $s_i$ is
\begin{multline}
    E=\sum_i F_{s_i}(\rho_i)+\frac12\sum_i\sum_{j\neq i}\phi_{s_is_j}(r_{ij})
    +\frac12\sum_i\sum_{\alpha}\big(\mu_i^{\alpha}\big)^2\\
    +\frac12\sum_i\sum_{\alpha,\beta}\big(\lambda_i^{\alpha\beta}\big)^2-\frac16\sum_i\nu_i^2 ,
\label{eq:adp}
\end{multline}
where $\alpha,\beta\in\{x,y,z\}$ label Cartesian components. The first two terms are exactly those of the EAM~\cite{Daw1983_EAM,Daw1984_EAM}: the first term represents an embedding energy that depends on the electron density $\rho_i=\sum_{j\neq i}\rho_{s_j}(r_{ij})$ at atom $i$, and the second term is a pair interaction potential. The remaining terms penalize nonzero dipole and traceless quadrupole moments of the local environment, which vanish when the environment is cubic in both geometry and chemistry, through the sums
\begin{align}
    \mu_i^\alpha&=\sum_{j\neq i}u_{s_is_j}(r_{ij})\,r_{ij}^\alpha \\
    \lambda_i^{\alpha\beta}&=\sum_{j\neq i}w_{s_is_j}(r_{ij})\,r_{ij}^\alpha r_{ij}^\beta,
\label{eq:mulam}
\end{align}
with $\nu_i=\sum_\alpha\lambda_i^{\alpha\alpha}$, and where $r_{ij}^\alpha$ is the $\alpha$ component of the vector from atom $j$ to atom $i$. Each function depends on the species involved. An $N_{\rm sp}$-component interatomic potential contains $N_{\rm sp}$ embedding functions, $N_{\rm sp}$ density functions, and $N_{\rm sp}(N_{\rm sp}+1)/2$ functions of each of the types $\phi$, $u$ and $w$.

\subsection{Averaging over random site occupations}\label{sec:averaging}

In a random substitutional alloy we keep the atomic positions fixed and let each site $i$ be occupied by species $X$ with probability $p_i^X$, independently of all other sites. For an average-host site, $p_i^X=c_X$ is the alloy composition, whereas for a real atom of species $X_0$, $p_i^X$ is one for $X=X_0$ and zero otherwise. Here, we seek the average $\langle E\rangle$ over all occupations at given fixed positions. The pair and angular energies contain the occupations only through sums over neighbors and through squares of such sums, so two rules suffice, together with the independence of distinct sites: the average of a sum is the sum of the averages, and the average of a square is the square of the average plus the variance. Independence refers to distinct sites: in a periodic cell, every neighbor within the cutoff must be a distinct site rather than an image of the same site, which holds for all explicit random-alloy cells used here. The embedding energy, a nonlinear function of a sum, is the one term these rules do not cover and is treated in Sec.~\ref{sec:closures}. The derivation is given in component form in Appendix~\ref{app:angular}.

For independently occupied distinct lattice sites, each bond contributes the configurationally averaged pair interaction, defined as
\begin{equation}
    \bar\phi_{ij}(r)=\sum_{X,Y}p_i^Xp_j^Y\phi_{XY}(r).
\end{equation}
For two host sites this is the concentration-weighted average of all pair functions. For a real atom $X_0$ in the host it reads $\sum_Yc_Y\phi_{X_0Y}$, as in the EAM A-atom~\cite{Varvenne2016_aatom}.

Consider an atom $i$ occupied by species $X$. The subscript $X$ on the averages below denotes this conditioning, and neighbor sums exclude the central site. Its dipole component $\mu_i^\alpha$ is a sum of independent random contributions, one per neighbor and its square therefore averages to the square of its average plus the sum of the neighbor variances,
\begin{multline}
    \big\langle(\mu_i^\alpha)^2\big\rangle_X=\Big(\sum_j\bar u_{X,j}(r_{ij})\,r_{ij}^\alpha\Big)^2\\
    +\sum_j\mathrm{Var}_j[u_X](r_{ij})\,\big(r_{ij}^\alpha\big)^2 ,
\label{eq:musq}
\end{multline}
with the average and variance of the dipole function over the species of neighbor $j$ (and analogously $\bar w_{X,j}$ and $\mathrm{Var}_j[w_X]$ for the quadrupole function),
\begin{equation}
    \bar u_{X,j}=\sum_Yp_j^Yu_{XY},\qquad \mathrm{Var}_j[u_X]=\sum_Yp_j^Yu_{XY}^2-\bar u_{X,j}^2 .
\label{eq:var}
\end{equation}
The first term of Eq.~(\ref{eq:musq}) is the squared dipole of an environment of average neighbors and is evaluated like the ordinary ADP dipole, but with one set of averaged functions $\bar u_{X,j}$ for each possible species $X$ of the central atom. The second term represents the occupation-variance contribution that is absent when the angular functions are averaged directly. Summed over $\alpha$, it no longer depends on the bond direction, because $\sum_\alpha(r_{ij}^\alpha)^2=r_{ij}^2$, so it acts as a pair potential. The quadrupole terms behave the same way, with $\sum_{\alpha\beta}(r_{ij}^\alpha r_{ij}^\beta)^2=r_{ij}^4$. Collecting the angular terms of Eq.~(\ref{eq:adp}) and averaging over the central species gives
\begin{equation}
    \langle E_{{\rm ang},i}\rangle=\sum_Xp_i^X\,\bar E^X_{{\rm ang},i}+\sum_{j\neq i}g_{i\leftarrow j}(r_{ij}),
\label{eq:angavg}
\end{equation}
where $\bar E^X_{{\rm ang},i}$ is the angular energy of Eq.~(\ref{eq:adp}) evaluated with the averaged functions
$\bar u_{X,j}$ and $\bar w_{X,j}$, and
\begin{equation}
    g_{i\leftarrow j}(r)=\sum_Xp_i^X\Bigg[\frac12\mathrm{Var}_j[u_X](r)\,r^2+\frac13\mathrm{Var}_j[w_X](r)\,r^4\Bigg]
\label{eq:g}
\end{equation}
is the fluctuation energy that neighbor $j$ adds to atom $i$, and the factor $\frac13=\frac12-\frac16$ combines the two quadrupole terms. Because every bond contributes to the angular energies of both of its atoms, the fluctuation term enters the total energy as an additional pair potential
\begin{equation}
    v_{ij}(r)=g_{i\leftarrow j}(r)+g_{j\leftarrow i}(r),
\label{eq:vcorr}
\end{equation}
which is added to $\bar\phi_{ij}$ in the bond sum of Eq.~(\ref{eq:adp}), so that
\begin{equation}
    \sum_i\sum_{j\neq i}g_{i\leftarrow j}=\frac12\sum_i\sum_{j\neq i}v_{ij}.
\end{equation}
For two host sites of the same composition, 
\begin{equation}
    v=\sum_Xc_X[\mathrm{Var}[u_X]r^2+\frac23\mathrm{Var}[w_X]r^4].
\end{equation}
The species of a real atom is deterministic, so the variance terms it contributes as a neighbor vanish. Consequently, the pair, angular and fluctuation terms are exact
for independent occupations.

The density $\rho_i$ is also a sum of independent contributions, with mean and variance
\begin{equation}
    \bar\rho_i=\sum_{j\neq i}\bar\rho_j(r_{ij}),\qquad \tau_i=\sum_{j\neq i}\mathrm{Var}_j[\rho](r_{ij}),
\label{eq:tau}
\end{equation}
where $\bar\rho_j=\sum_Yp_j^Y\rho_Y$ and $\mathrm{Var}_j[\rho]=\sum_Yp_j^Y\rho_Y^2-\bar\rho_j^2$. 
The nonlinear embedding energy depends on the full distribution of $\rho_i$, obtained by convolving the discrete contributions of the neighbors (Appendix~\ref{app:embedding}). It is the only term we approximate, using the embedding closures introduced below, approximations that express this average through the mean and variance of $\rho_i$. 

The averaging applies at any prescribed atomic positions, not only on a perfect lattice, and forces follow by differentiating the averaged energy at fixed occupation probabilities. The probabilities are attached to the particles and may differ from site to site, for example across a composition gradient, but they do not evolve, so the model describes a prescribed composition field and not its change by diffusion or segregation.

Configurational averaging and atomic relaxation are distinct operations. For the exact average under common constraints, 
$\left\langle \min_{\vb R}E_{\mathcal C}(\vb R) \right\rangle \le \min_{\vb R}\left\langle E_{\mathcal C}(\vb R)\right\rangle$, where $E_{\mathcal C}(\vb R)$ is the energy of occupation configuration $\mathcal C$ at positions $\vb R$,
because each configuration can relax independently. The host relaxes around defects and real atoms but cannot retain the configuration-dependent relaxation fields of a random alloy. The relaxed comparisons in Sec.~\ref{sec:results} assess this limitation. For formation and interaction energies, which subtract separately minimized energies, the host--alloy difference has no fixed sign.

\subsection{Embedding closures and the model hierarchy}\label{sec:closures}

Mean-field embedding evaluates the embedding function at the mean density, $\langle F(\rho_i)\rangle\approx\bar F_i(\bar\rho_i)$, where $\bar F_i=\sum_Xp_i^XF_X$. This is the approximation used in the standard EAM A-atom approach~\cite{Varvenne2016_aatom} and it neglects the effect of density fluctuations on the nonlinear embedding energy. The neglected term is the second-order, density-variance contribution identified in Ref.~\cite{Varvenne2016_aatom} and in earlier effective-atom and second-order treatments of EAM alloys~\cite{Najafabadi1991_alloy,Asta1996_soe}, where it was found to be small for bulk alloys. Section~\ref{sec:results} shows that it is not negligible for tabulated embedding functions with local structure. 

To account for these fluctuations, we approximate the site-density distribution by a normal distribution with the mean and variance of Eq.~(\ref{eq:tau}), \begin{equation} 
    \langle F(\rho_i)\rangle\approx \int_{-\infty}^{\infty} \bar F_i\big(\bar\rho_i+\sqrt{\tau_i}\,z\big) \frac{e^{-z^2/2}}{\sqrt{2\pi}}\,dz . 
\label{eq:gauss} 
\end{equation} 
We use a normal distribution with the exact mean and variance as the closure: the site density is a sum of independent contributions from many neighbors, so its distribution approaches a normal distribution whose mean and variance, Eq.~(\ref{eq:tau}), are known exactly. The resulting Gaussian-averaged embedding introduces no fitted parameters, its width vanishes when the site density is deterministic, and it can be evaluated in closed form for tabulated functions. The closure is most accurate when many neighbors contribute comparably to the density variance and weakest when a few dominate. Appendix~\ref{app:embedding} analyzes the closure error and its dependence on the site environment.

For smooth embedding functions, Gaussian averaging recovers the second-order correction $\frac12\bar F_i''(\bar\rho_i)\tau_i$ as its leading small-fluctuation term. Unlike a truncated expansion, it also provides a smooth embedding energy for positive variance when tabulated functions have discontinuous higher derivatives. For the interpolation used here, the second-order closure can produce discontinuous energies and forces~\cite{SM}. The Gaussian average is evaluated in closed form for the tabulated functions, as detailed in the Supplemental Material~\cite{SM}. 

We compare three models, labeled by their treatment of the embedding energy and of the angular fluctuations. GE (Gaussian embedding) uses the exact pair and angular averages, including the fluctuation pair term, with Gaussian-averaged embedding. AE (angular average, mean-field embedding) uses the same exact pair and angular averages with mean-field embedding, and is the direct ADP analog of the EAM A-atom. MF (mean field) omits the fluctuation pair term from AE as well, and is included only to isolate its contribution.

\subsection{Real atoms, the solute sum rule, and the EAM and Finnis--Sinclair limits}\label{sec:realatoms}

Since, in the averaged energy, real atoms and host sites differ only in their occupation-probability vectors, both are described by the same expressions, and a real atom in the host is the ADP generalization of the mixed A-atom/real-atom potential of Ref.~\cite{Varvenne2016_aatom}. With all other site probabilities fixed, the exact average is linear in the occupation-probability vector of each site. At fixed positions the solute energies $E^X_{\rm sol}$ of the exact average, defined in Sec.~\ref{sec:defects}, therefore obey the sum rule $\sum_Xc_XE^X_{\rm sol}=0$. An embedding closure breaks this linearity, because the embedding energies of the neighbors of site $i$ depend on $p_i$ nonlinearly through $\bar F_j(\bar\rho_j)$ and $\tau_j$, and the fixed-position sum rule then becomes a consistency diagnostic of the closure.

For EAM potentials ($u=w=0$) the angular and fluctuation terms vanish, so AE and MF coincide with the A-atom of Ref.~\cite{Varvenne2016_aatom}, and GE replaces its mean-field embedding by Gaussian-averaged embedding. In Finnis--Sinclair-type potentials~\cite{Finnis1984_FS}, the density contributed by a neighbor of species $Y$ also depends on the species $X$ of the receiving atom, $\rho_{YX}(r)$. The density at a site then has a separate mean and variance for each possible species of the site, $\bar\rho_i^X=\sum_j\sum_Yp_j^Y\rho_{YX}(r_{ij})$ and $\tau_i^X=\sum_j\mathrm{Var}_j[\rho_{\cdot X}](r_{ij})$, where the variance is taken over the species $Y$ of neighbor $j$ at fixed $X$, and the embedding energy becomes $\sum_Xp_i^X\langle F_X(\rho_i^X)\rangle$, with the same closures.

%==============================================================================
\section{Results} \label{sec:results} %============================================================================== 
\begin{figure*}[!t]
\includegraphics[width=\textwidth]{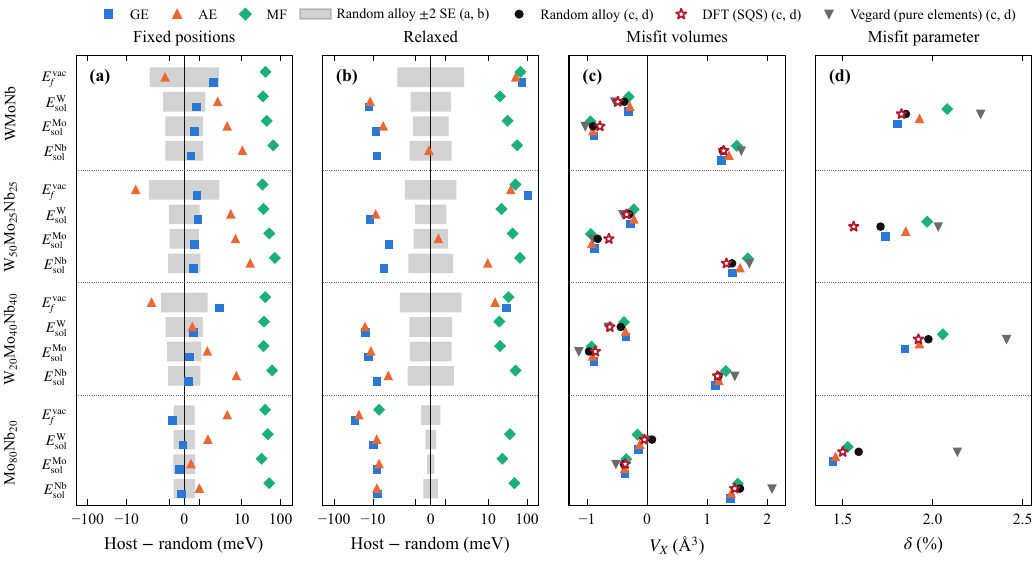}
\caption{Host deviations from random-alloy averages for four W--Mo--Nb alloys: vacancy formation and solute energies (a) at fixed perfect-lattice positions and (b) after independent relaxation, with gray bars indicating $\pm2$ standard errors of the random-alloy reference and horizontal axes that are linear within $\pm2$~meV and logarithmic beyond; (c) relaxed solute misfit volumes and (d) misfit parameter $\delta$ of the random alloy, the hosts, DFT special quasirandom structures~\cite{SM}, and the Vegard estimate from the pure-element atomic volumes of the same potential. In Mo$_{80}$Nb$_{20}$, W is a dilute solute and enters $\delta$ with zero weight.}
\label{fig:defects}
\end{figure*}

We benchmark the hosts against explicit random alloys described by the same parent multi-element potential and evaluated with the stock pair style. The primary system studied here is the W--Mo--Nb ADP of Starikov \textit{et al.}~\cite{Starikov2024_WMoNb_adp}, considered at the compositions WMoNb (equiatomic), W$_{50}$Mo$_{25}$Nb$_{25}$, W$_{20}$Mo$_{40}$Nb$_{40}$ and Mo$_{80}$Nb$_{20}$, with subscripts denoting atomic percentages. The Fe--Cr ADP of Ref.~\cite{Starikov2022_FeCrH_adp} and EAM and Finnis--Sinclair potentials are considered in Sec.~\ref{sec:eam}. The averaged model is implemented as a LAMMPS~\cite{LAMMPS} pair style, which reads standard multi-element ADP, EAM, and Finnis--Sinclair files, and assigns each atom type either an elemental species or a composition. A separate pair style is needed because the averaged model cannot be written as a stock ADP file: its angular energy carries one dipole and quadrupole per possible central species, Eq.~(\ref{eq:angavg}), its Gaussian-averaged embedding depends on $\tau_i$ as well as on $\bar\rho_i$, and the averaged angular functions at the two ends of a real/host bond differ, whereas those of a stock file are symmetric. Installation and usage instructions are distributed with the code. The Supplemental Material~\cite{SM} collects the implementation and verification details, the calculation protocols and convergence checks for all results below, and the additional comparisons referred to in the text. Random replicas either draw every site occupation independently at the nominal composition, which is the ensemble of the theory, or fix the species counts exactly (exact-count replicas). Fixed-position comparisons use the former and relaxed comparisons the latter unless stated otherwise~\cite{SM}. Independent density-functional-theory (DFT) reference values for the four compositions, obtained with special quasirandom structures~\cite{Zunger1990_sqs} and the PBE functional~\cite{Perdew1996} in VASP~\cite{Kresse1996b}, are included in Table~\ref{tab:bulk}, Figs.~\ref{fig:defects}(c) and \ref{fig:defects}(d) and the Supplemental Material to distinguish the accuracy of the parent potential from that of the averaging~\cite{SM}. 

In what follows, we use two complementary comparisons. In a fixed-position comparison, the host and random alloy share the same atomic coordinates and simulation cell. Unless stated otherwise, these correspond to a perfect lattice at the GE-host lattice constant $a_{\rm ref}$, with independent site occupations at the nominal composition for the random alloy. This comparison isolates the embedding closure. In the relaxed comparison, each random replica and the host are minimized independently. Their difference includes configuration-dependent relaxation associated with local chemical disorder and measures the \textit{practical accuracy} of the host, as in earlier A-atom work~\cite{Varvenne2016_aatom}. Separate fixed-position calculations with exact species counts quantify the finite-cell ensemble difference~\cite{SM}.

\begin{table*}[!t]
\caption{\label{tab:bulk}Bulk properties of four W--Mo--Nb alloys at fixed perfect-lattice positions at the GE lattice constant $a_{\rm ref}$ (the GE value of the relaxed columns) and after independent relaxation. Fixed-position elastic constants are clamped-atom stress--strain tangents at the common GE cell, without prestress correction; relaxed constants include atomic relaxation under strain. Random-alloy rows give means with standard errors in parentheses. Absolute values are given in eV/atom for $E$,
\AA\ for $a_0$, and GPa for $C_{ij}$. Host rows give deviations from the corresponding random-alloy reference: $\Delta E$ in meV/atom, $\Delta a_0$ in m\AA, and $\Delta C_{ij}$ in GPa. DFT rows give absolute relaxed values from PBE special-quasirandom-structure calculations, with standard errors over three 128-atom realizations in parentheses, which measure the scatter between realizations and not the $k$-point convergence of about 3~GPa~\cite{SM}.}
\begin{ruledtabular}
\begin{tabular}{llcccc@{\hspace{1.5em}}cccc}
 & & \multicolumn{4}{c}{Fixed positions} & \multicolumn{4}{c}{Relaxed} \\
Alloy & & $E$ & $C_{11}$ & $C_{12}$ & $C_{44}$ & $a_0$ & $C_{11}$ & $C_{12}$ & $C_{44}$ \\
\hline
WMoNb & random & $-7.7957(1)$ & $457.9(1)$ & $202.4(1)$ & $139.9(1)$ & $3.2129(1)$ & $463.9(3)$ & $205.8(3)$ & $137.5(1)$ \\
 & DFT & -- & -- & -- & -- & $3.2125(3)$ & $420.0(12)$ & $154.6(6)$ & $89.5(9)$ \\
 & GE & $-0.05$ & $-0.04$ & $-0.10$ & $-0.13$ & $-1.8$ & $-6.0$ & $-3.5$ & $+2.3$ \\
 & AE & $-4.8$ & $+2.7$ & $+7.9$ & $-3.2$ & $-2.1$ & $-1.6$ & $+5.9$ & $-1.1$ \\
 & MF & $-47.0$ & $-26.5$ & $-3.4$ & $-13.6$ & $-3.8$ & $-30.2$ & $-6.3$ & $-13.0$ \\
\addlinespace
W$_{50}$Mo$_{25}$Nb$_{25}$ & random & $-8.0559(1)$ & $440.0(1)$ & $187.2(1)$ & $138.3(1)$ & $3.2067(1)$ & $447.0(3)$ & $194.8(3)$ & $140.0(1)$ \\
 & DFT & -- & -- & -- & -- & $3.2055(1)$ & $442.2(3)$ & $164.9(1)$ & $103.2(1)$ \\
 & GE & $+0.04$ & $-0.29$ & $-0.24$ & $-0.03$ & $-0.6$ & $-7.3$ & $-7.8$ & $-1.7$ \\
 & AE & $-6.0$ & $+24.1$ & $+29.5$ & $-3.7$ & $-1.6$ & $+17.1$ & $+21.3$ & $-7.0$ \\
 & MF & $-46.2$ & $-7.6$ & $+20.8$ & $-11.7$ & $-2.9$ & $-13.5$ & $+12.9$ & $-17.0$ \\
\addlinespace
W$_{20}$Mo$_{40}$Nb$_{40}$ & random & $-7.5856(1)$ & $463.9(1)$ & $208.5(1)$ & $134.5(1)$ & $3.2176(1)$ & $473.4(3)$ & $211.6(3)$ & $128.5(1)$ \\
 & DFT & -- & -- & -- & -- & $3.2191(1)$ & $404.5(3)$ & $146.8(1)$ & $79.2(2)$ \\
 & GE & $-0.06$ & $+0.30$ & $+0.23$ & $-0.17$ & $-2.8$ & $-9.2$ & $-2.8$ & $+5.8$ \\
 & AE & $-3.5$ & $-8.6$ & $-4.3$ & $-2.4$ & $-2.2$ & $-21.0$ & $-9.1$ & $+3.7$ \\
 & MF & $-46.1$ & $-32.0$ & $-16.2$ & $-13.1$ & $-4.4$ & $-36.2$ & $-16.8$ & $-7.2$ \\
\addlinespace
Mo$_{80}$Nb$_{20}$ & random & $-7.0025(1)$ & $546.3(1)$ & $231.4(1)$ & $120.3(1)$ & $3.1858(1)$ & $569.5(3)$ & $257.4(2)$ & $124.0(1)$ \\
 & DFT & -- & -- & -- & -- & $3.1887(1)$ & $429.9(1)$ & $145.3(2)$ & $85.2(1)$ \\
 & GE & $-0.05$ & $-0.29$ & $-0.31$ & $0.00$ & $+1.2$ & $-23.5$ & $-26.4$ & $-3.6$ \\
 & AE & $-0.9$ & $-1.6$ & $-0.1$ & $0.0$ & $+1.5$ & $-26.8$ & $-28.0$ & $-3.9$ \\
 & MF & $-36.5$ & $-5.2$ & $-5.9$ & $-3.8$ & $-1.6$ & $-22.2$ & $-29.3$ & $-4.8$ \\
\addlinespace
\end{tabular}
\end{ruledtabular}
\end{table*}

\subsection{Equation of state, elastic constants and mixing energies}
\label{sec:bulk}

Elastic constants are stress--strain tangents for strains of $\pm10^{-4}$ about the reference cell, with atomic positions clamped or relaxed, projected onto cubic symmetry. On the perfect host lattice, inversion symmetry leaves no internal forces under homogeneous strain, so clamped-atom and relaxed-atom constants coincide. The random-alloy references average independent-occupation replicas of 1458 atoms at fixed positions and independently relaxed exact-count replicas. Replica counts, cell sizes and convergence checks of all benchmarks are listed in Table~SI of the Supplemental Material~\cite{SM}.

Figure~\ref{fig:eos} compares the equation of state, i.e., the energy-volume curve of equiatomic WMoNb over a broad range of compression and expansion. At fixed positions, GE closely reproduces the random-alloy energy throughout most of this range, with appreciable deviations only under strong compression. AE shows larger, nonmonotonic deviations associated with structure in the tabulated W embedding function. Mean-field embedding samples this function at a single density, whereas GE averages over the distribution of site densities. MF underestimates the energy markedly, highlighting that the angular fluctuation term is essential for this potential. 

\begin{figure}[!t]
\includegraphics[width=\columnwidth]{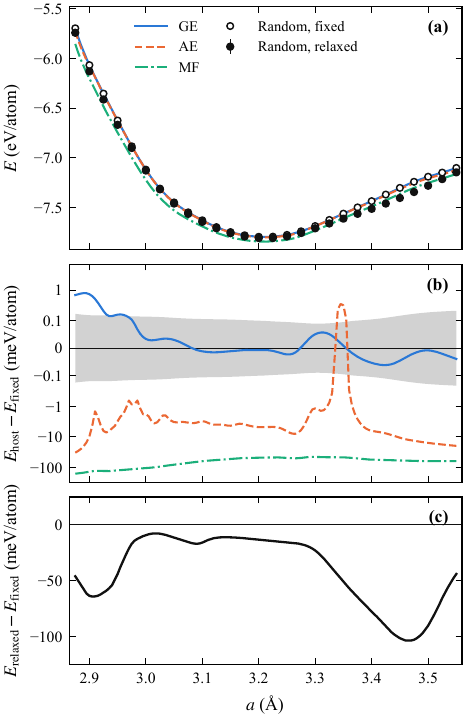}
\caption{Equation of state of equiatomic WMoNb for the GE (Gaussian embedding), AE (angular average, mean-field embedding) and MF (mean field, no fluctuation term) hosts. (a) Energies of the hosts (lines) and of the random alloy at fixed perfect-lattice positions (open circles, independent-occupation replicas) and after atomic relaxation at fixed cell (filled circles, exact-count replicas). (b) Host energies relative to the fixed-position random alloy with independent occupations. The same replica occupations are used at every lattice constant. The vertical axis in (b) is linear within $\pm 0.1\text{ meV/atom}$ and logarithmic beyond. (c) Random-alloy relaxation energy, $E_{\rm relaxed}-E_{\rm fixed}$, of the exact-count replicas of (a). Gray bands in (b) indicate $\pm2$ standard errors of the random-alloy reference. 
}
\label{fig:eos}
\end{figure}

Atomic relaxation lowers the random-alloy energy further, as shown in Fig.~\ref{fig:eos}(c). This additional lowering is most pronounced under expansion, coinciding with larger local displacements and with the region where the fixed-lattice energy is concave in volume~\cite{SM}. The magnitude of the relaxation energy subsequently decreases again, together with the local displacements. A second maximum of about 60~meV/atom under compression, near $a=2.9$~\AA, likewise coincides with root-mean-square displacements of about 0.3~\AA\ while the structure remains bcc~\cite{SM}.

Table~\ref{tab:bulk} extends the comparison to four alloy compositions. At fixed positions, GE reproduces the random-alloy energies to within 0.1~meV/atom, the statistical precision of the reference, and the clamped-atom elastic constants to within approximately 0.3~GPa across the four compositions. AE and MF show larger deviations in every case except $C_{12}$ and $C_{44}$ of Mo$_{80}$Nb$_{20}$, where AE is at least as accurate. The improvement is largest for W$_{50}$Mo$_{25}$Nb$_{25}$, where mean-field embedding gives substantial deviations in $C_{11}$ and $C_{12}$. After independent relaxation, the static displacements of the random-alloy geometry stiffen its longitudinal constants, partly offset by internal relaxation under strain, and the host retains neither effect~\cite{SM}. The DFT rows show that the parent potential is stiffer than DFT, by 35--50~GPa in the relaxed $C_{44}$ and by more than 100~GPa in $C_{11}$ and $C_{12}$ of Mo$_{80}$Nb$_{20}$, differences much larger than the averaging error for these constants~\cite{SM}.

\begin{figure}[!t]
\includegraphics[width=\columnwidth]{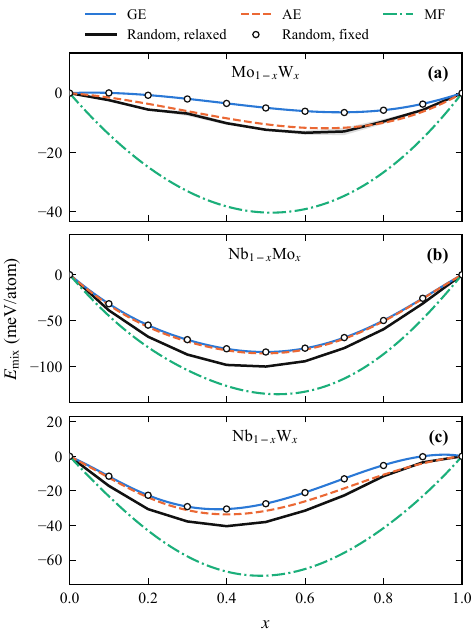}
\caption{Mixing energies along (a) Mo$_{1-x}$W$_x$, (b) Nb$_{1-x}$Mo$_x$ and (c) Nb$_{1-x}$W$_x$. Random-alloy results are shown after atomic and cell relaxation (line with a $\pm2$ standard-error band narrower than the line width) and at fixed perfect-lattice positions at the GE lattice constant (open circles). Hosts are evaluated at their own equilibrium lattice constants.}
\label{fig:mixing}
\end{figure}

Figure~\ref{fig:mixing} shows the mixing energies, computed as $E_{\rm mix}(x)=E(x)-(1-x)E_A-xE_B$, along the three binaries relative to the pure elements described by the same potential. Because the hosts and the pure elements are evaluated at their own equilibrium lattice constants, the AE and MF differences from the fixed-position reference include their lattice-constant changes.

The single-species host is naturally exact at the endpoints. At intermediate compositions, GE closely follows the fixed-position random-alloy results, whereas AE and MF again show larger deviations. Independent relaxation lowers the random-alloy mixing energies further, by 7--17~meV/atom at the equiatomic compositions. For Mo--W this more than doubles the magnitude of the negative mixing energy. There, the apparent agreement of AE with the relaxed alloy results from compensation between embedding-closure and relaxation effects. Surface-energy comparisons are provided in the Supplemental Material~\cite{SM}.

\begin{table}[!tb]
\caption{\label{tab:defects_main}Point defects and stacking faults of equiatomic WMoNb. Random-alloy values are means with standard errors in parentheses. Host columns give deviations from the random-alloy reference, in meV for vacancy, solute and solute--fault interaction energies, mJ/m$^2$ for fault energies, and \AA$^3$ for misfit volumes; deviations are computed from unrounded means.}
\begin{ruledtabular}
\begin{tabular}{lcrrr}
 & Random & \multicolumn{3}{c}{Host $-$ random} \\
 & & \multicolumn{1}{c}{GE} & \multicolumn{1}{c}{AE} & \multicolumn{1}{c}{MF} \\
\hline
\multicolumn{5}{l}{\emph{Point defects, fixed positions}} \\
$E^{\rm vac}_f$ (eV) & $3.043(1)$ & $+2$ & $-1$ & $+41$ \\
$E^{\rm W}_{\rm sol}$ (eV) & $-1.045(1)$ & $+1$ & $+2$ & $+35$ \\
$E^{\rm Mo}_{\rm sol}$ (eV) & $0.924(1)$ & $+1$ & $+4$ & $+44$ \\
$E^{\rm Nb}_{\rm sol}$ (eV) & $0.119(1)$ & $0$ & $+10$ & $+65$ \\
\multicolumn{5}{l}{\emph{Point defects, relaxed}} \\
$E^{\rm vac}_f$ (eV) & $2.902(1)$ & $+74$ & $+52$ & $+67$ \\
$E^{\rm W}_{\rm sol}$ (eV) & $-1.040(1)$ & $-13$ & $-12$ & $+20$ \\
$E^{\rm Mo}_{\rm sol}$ (eV) & $0.926(1)$ & $-9$ & $-6$ & $+32$ \\
$E^{\rm Nb}_{\rm sol}$ (eV) & $0.112(1)$ & $-8$ & $0$ & $+55$ \\
$V_{\rm W}$ (\AA$^3$) & $-0.378(5)$ & $+0.06$ & $+0.09$ & $+0.07$ \\
$V_{\rm Mo}$ (\AA$^3$) & $-0.901(4)$ & $+0.01$ & $0.00$ & $-0.04$ \\
$V_{\rm Nb}$ (\AA$^3$) & $1.261(4)$ & $-0.02$ & $+0.10$ & $+0.23$ \\
\multicolumn{5}{l}{\emph{Stacking faults, relaxed normal to the fault}} \\
$\gamma_{\{110\}}(b/2)$ (mJ/m$^2$) & $1425(5)$ & $+10$ & $-50$ & $-87$ \\
$\gamma_{\{112\}}(b/2)$ (mJ/m$^2$) & $1506(6)$ & $-4$ & $-63$ & $-89$ \\
$\gamma^{\rm max}_{\{112\}}$ (mJ/m$^2$) & $1528(6)$ & $+30$ & $-25$ & $-53$ \\
$E^{\rm W}_{\rm int}$, $\{110\}$ (meV) & $99(5)$ & $-12$ & $+3$ & $+6$ \\
$E^{\rm Mo}_{\rm int}$, $\{110\}$ (meV) & $52(6)$ & $+9$ & $+39$ & $+45$ \\
$E^{\rm Nb}_{\rm int}$, $\{110\}$ (meV) & $-135(5)$ & $-14$ & $-2$ & $0$ \\
\end{tabular}
\end{ruledtabular}
\end{table}

\subsection{Point defects and real solutes}
\label{sec:defects}

Defects are computed in 1458-atom cells with the cell held fixed. The vacancy formation energy is computed as $E^{\rm vac}_f=E_{N-1}-(N-1)E_N/N$, where $E_N$ and $E_{N-1}$ are the energies before and after removing one atom, respectively. The solute energy, $E^X_{\rm sol}=E_N(i\to X)-E_N$, is the energy change upon replacing the atom at site $i$ by species $X$. In the host, one average site is replaced by a real atom~\cite{Varvenne2016_aatom}. In the random alloy the average runs over all sites, including those already occupied by $X$, which contribute zero. The vacancy energy uses the mean alloy energy per atom as its reservoir, and the solute quantity is a replacement energy rather than a species-resolved chemical potential. The misfit volume $V_X=V\Delta P_X/B$ is obtained in linear response from the pressure change $\Delta P_X$ upon relaxed substitution at fixed cell volume $V$, positive for a solute that raises the pressure, using the relaxed-atom bulk modulus $B$ of the same system. For the random alloy, the ratio is formed for each replica before averaging.

Defect energies vary strongly between sites, largely according to the species of the removed or replaced atom. The random-alloy averages run over every site of each replica, are stratified by that species and use control variates~\cite{Glasserman2003}, with standard errors from a joint bootstrap over whole replicas~\cite{Efron1993_bootstrap}.

At fixed positions, GE closely reproduces the random-alloy vacancy and solute energies, as shown in Fig.~\ref{fig:defects}(a) and Table~\ref{tab:defects_main}. The small residual vacancy differences are consistent with embedding-closure errors accumulated over the sites surrounding the vacancy~\cite{SM} and with the statistical precision of the reference. AE gives larger solute-energy deviations, while omitting the angular fluctuation term in MF shifts both vacancy and solute energies. The fixed-position GE solute energies also satisfy the sum rule of Sec.~\ref{sec:realatoms} to within 0.1~meV, whereas AE leaves residuals of up to 8~meV and MF adds the omitted fluctuation energy to them~\cite{SM}. 

After independent relaxation, real solutes in the GE host reproduce the random-alloy solute energies to within approximately 16~meV across the four compositions, but vacancy formation energies show larger, composition-dependent offsets, as seen in Fig.~\ref{fig:defects}(b): the host overestimates them in the W-containing alloys by 30--105~meV, whereas it underestimates the vacancy formation energy by 29~meV for Mo$_{80}$Nb$_{20}$. These offsets arise primarily from configuration-dependent relaxation. Vacancy formation allows additional local relaxation in the chemically disordered alloy that is absent from the homogeneous host, and for WMoNb relaxation lowers the vacancy formation energy by about 140~meV in the random alloy but only by about 70~meV in the host (Table~\ref{tab:defects_main}). Occupations redrawn at fixed relaxed vacancy geometries give embedding-closure contributions of only $-3\pm9$~meV for WMoNb and $-1\pm6$~meV for W$_{50}$Mo$_{25}$Nb$_{25}$, at most about 20~meV of their 74 and 105~meV offsets~\cite{SM}, and we assume the same origin at the other two compositions. The offsets are not universal and are much smaller for the EAM and Finnis--Sinclair alloys of Sec.~\ref{sec:eam}~\cite{SM}. 

Figure~\ref{fig:defects}(c) compares the relaxed solute misfit volumes of the random alloy and the hosts with DFT and with the Vegard estimate $V_X=\Omega_X-\sum_Yc_Y\Omega_Y$ from the pure-element atomic volumes of the same potential. The random alloy lies within 0.19~\AA$^3$ of DFT and the GE host within 0.27~\AA$^3$ for every solute, whereas the Vegard estimate overestimates the misfit-volume magnitudes of the constituents by up to 0.6~\AA$^3$, most strongly for Nb. These differences accumulate in the misfit parameter $\delta=[\sum_Xc_XV_X^2]^{1/2}/(3\Omega)$, where $\Omega$ is the atomic volume, shown in Fig.~\ref{fig:defects}(d). The random alloy and the GE host are within 10\% and 12\% of DFT at all four compositions. The Vegard estimate lies 19--34\% above the random alloy of the same potential, and the DFT pure elements give 9--23\% above the DFT alloys~\cite{SM}. The hosts thus reproduce the sub-Vegard misfit of the random alloy, which the Vegard estimate misses, from a single relaxation per solute. The largest host--alloy difference occurs for W in Mo$_{80}$Nb$_{20}$, where W is an added solute rather than a constituent, and its misfit volume is negative in both descriptions at fixed positions and becomes positive only after relaxation of the random alloy~\cite{SM}. DFT gives a weakly negative value, so the positive relaxed value is a feature of the parent potential.

\subsection{Stacking faults and solute--fault interactions} \label{sec:gsf} 

Generalized stacking-fault energies~\cite{Vitek1968_gsf} are computed as $\gamma(d)=[E(d)-E(0)]/A$ in slabs with free surfaces normal to the fault. The slabs are 31--45~\AA\ thick, with in-plane dimensions larger than twice the cutoff, and use the mean relaxed lattice constant of the random alloy for both hosts and random alloy. The atoms above the fault plane, $(1\bar10)$ or $(11\bar2)$, are displaced by $d$ along $[111]$, and atomic relaxation is restricted to the direction normal to the fault. Here, $A$ is the fault area and $b$ is the magnitude of the $\frac12\langle111\rangle$ lattice translation along the displacement path.

Each displaced configuration is generated from the same unfaulted slab and relaxed independently. Comparisons between the curves use the common displacements. For the hosts, the lowest energy from the unperturbed and three randomly perturbed starting configurations is retained to avoid trapping in a symmetric state. Random-alloy curves average three fault locations in each replica before replica-level standard errors are computed.

The solute--fault interaction energy is 
\begin{equation} 
    E_{\rm int}^X = [E(b/2;X)-E(b/2)]-[E(0;X)-E(0)] 
\end{equation} 
for a solute $X$ in the atomic plane immediately above the fault, and has a positive sign when the solute raises the fault energy. We also measure the change in separation $\Delta$, of the two planes adjacent to the fault, relative to the relaxed unfaulted slab.

\begin{figure*}[!t]
\includegraphics[width=\textwidth]{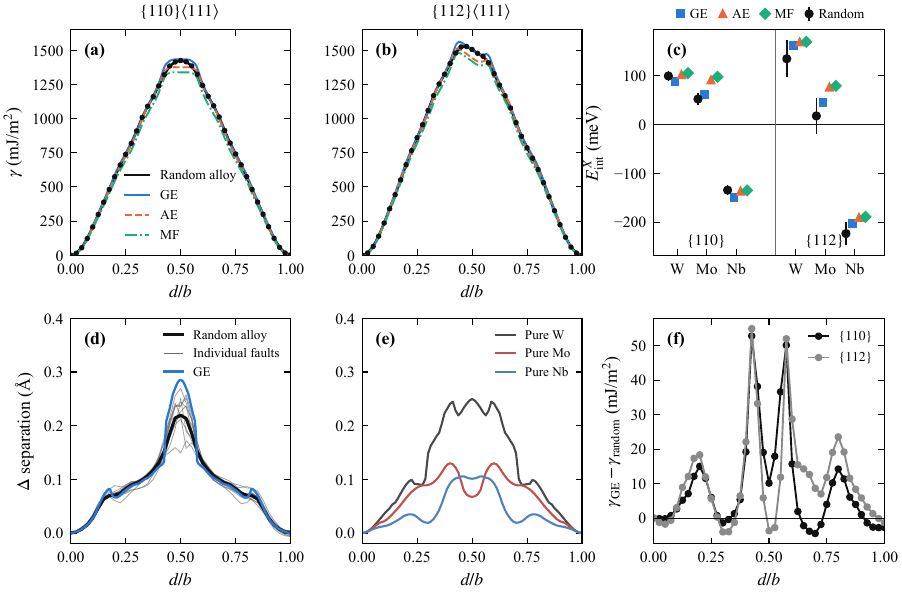}
\caption{Stacking faults and solute--fault interactions in equiatomic WMoNb. Generalized stacking-fault energies along $\langle111\rangle$ on (a) $\{110\}$ and (b) $\{112\}$, with atomic relaxation normal to the fault. (c) Solute--fault interaction energies at $d=b/2$ for solutes in the plane immediately above the fault. (d) Change in separation of the planes adjacent to the $\{110\}$ fault, relative to the unfaulted slab: random-alloy mean, selected individual faults, and GE host. (e) The corresponding separation changes for the pure elements at their own lattice constants. (f) GE fault energy minus the random-alloy mean. Random-alloy uncertainty bands and error bars indicate $\pm2$ replica-level standard errors.}
\label{fig:gsf}
\end{figure*}

Figure~\ref{fig:gsf} compares the fault energies and solute--fault interactions of equiatomic WMoNb. On $\{110\}$, GE closely reproduces the random-alloy maximum at $d=b/2$, whereas AE and MF slightly underestimate it. All three hosts nevertheless show shoulders on either side of $b/2$ that are absent from the random-alloy average. On $\{110\}$ these shoulders lie below the central maximum whereas on $\{112\}$ they raise the path maximum, so that GE slightly overestimates the maximum despite closely reproducing $\gamma(b/2)$. The corresponding values are listed in Table~\ref{tab:defects_main}.

The shoulders coincide with abrupt changes in the separation of the planes adjacent to the fault, as shown in Fig.~\ref{fig:gsf}(d). In the host, the separation increases sharply and then decreases again as slip proceeds. In the random alloy, the change is more gradual, both in individual faults and in the ensemble average. Site-resolved analysis shows that local displacements develop at different slip values in different chemical environments, smoothing the more collective response of the host~\cite{SM}. Similar abrupt changes occur in pure W described by the same potential, whereas pure Mo and Nb relax more smoothly, as shown in Fig.~\ref{fig:gsf}(e). The behavior is therefore not specific to configurational averaging. 

The host exceeds the random-alloy fault energy most strongly where their normal relaxation differs, as illustrated in Fig.~\ref{fig:gsf}(f). The random alloy can exploit configuration-dependent displacements that the host does not retain. Because fault energies subtract a separately relaxed unfaulted reference, their difference depends on the additional relaxation gained upon faulting, rather than on the relaxation of the faulted slab alone. Calculations with occupations redrawn at fixed relaxed geometries near the shoulders show that the GE embedding-closure error is small compared with the observed excess~\cite{SM}. The difference is therefore primarily associated with configuration-dependent relaxation.

Figure~\ref{fig:gsf}(c) compares solute--fault interaction energies obtained with real solutes in the hosts against explicit random-alloy averages. On $\{110\}$, GE agrees with the reference to within 15~meV for all three species, whereas AE and MF show larger deviations for Mo. On $\{112\}$, GE agrees with the reference within two standard errors, although the larger statistical uncertainty makes this comparison less discriminating. These interactions are demanding to sample in random alloys~\cite{Varvenne2016_aatom}. The reference calculations average paired substitution-energy differences over every site of the selected plane in each replica.

\subsection{Lattice dynamics}
\label{sec:phonons}

\begin{figure*}[!t]
\includegraphics[width=\textwidth]{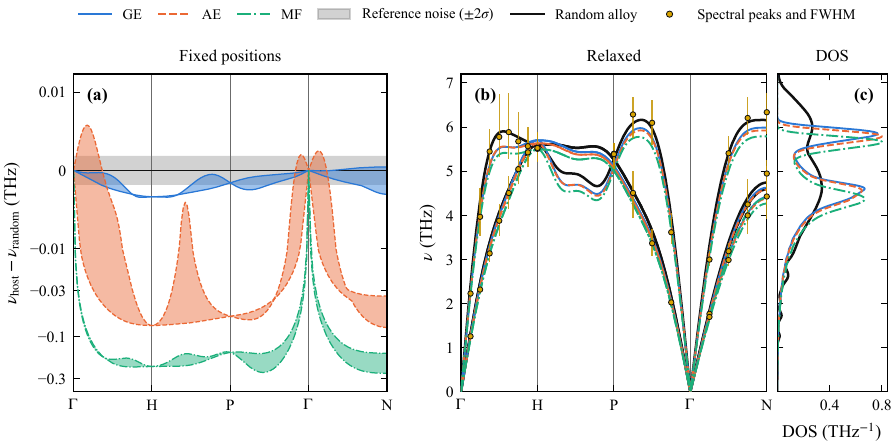}
\caption{Lattice dynamics of equiatomic WMoNb using the mean atomic mass. (a) Host dispersion minus the fixed-position random-alloy reference at $a_{\rm ref}$. Colored shading spans the three branches, and the gray band indicates $\pm2$ times the root-mean-square sampling noise of the reference. The vertical axis is linear within $\pm0.01$~THz and logarithmic beyond. (b) Relaxed random-alloy spectral peaks (dots; bars span the full width at half maximum of the spectrum smoothed with a Gaussian of standard deviation 0.06~THz), its averaged-force-constant dispersion (black), and host dispersions at their own equilibrium lattice constants. (c) Densities of states of the relaxed random alloy and hosts, normalized to unit area and smoothed with a Gaussian of standard deviation 0.08~THz, and the gray band indicates $\pm2$ standard errors over the six replicas, narrower than the line width.}
\label{fig:phonons}
\end{figure*}

Harmonic force constants~\cite{BornHuang1954} are obtained by the finite-displacement method~\cite{Parlinski1997_phonon}, using central differences of the forces for displacements of $\pm0.01$~\AA\ along each Cartesian direction of sites selected uniformly in each random-alloy replica, independently of the chemical occupations. The force-constant blocks between each displaced atom and all other atoms are grouped by their reference-lattice vector, averaged over displaced sites and replicas, and projected onto cubic symmetry. The relaxed reference evaluates the force constants about the relaxed positions and assigns them to the ideal-reference lattice vectors. For the hosts, one displaced atom suffices because all sites are symmetry equivalent. All dispersions in this section use the mean atomic mass $\bar m=\sum_Xc_Xm_X$. Unless stated otherwise, deviations are root-mean-square frequency differences over the three branches along $\Gamma$--H--P--$\Gamma$--N.

At fixed positions and occupation probabilities, differentiation commutes with the configurational average wherever the derivatives exist:
\begin{equation} 
    \frac{\partial^2\langle E_{\mathcal C}(\vb R)\rangle}  {\partial\vb R\,\partial\vb R} = \left\langle \frac{\partial^2E_{\mathcal C}(\vb R)}  {\partial\vb R\,\partial\vb R} \right\rangle . 
\end{equation} 
The averaged force constants estimate the harmonic interactions of the configurationally averaged energy. Figure~\ref{fig:phonons}(a) shows that GE deviates from the corresponding dispersion by 0.002~THz root-mean-square within the common 432-atom finite-displacement representation, about twice the reference sampling noise of 0.0009~THz. This close agreement is consistent with the fixed-position elastic constants, whereas AE and MF show much larger deviations.

After independent relaxation, this identity no longer connects the host with the random-alloy reference. Figures~\ref{fig:phonons}(b) and \ref{fig:phonons}(c) therefore assess the host as an effective medium. For the spectral functions, full harmonic Hessians are computed for six relaxed 1024-atom replicas. The modes are unfolded onto plane waves at wave vectors commensurate with the supercell, with polarization-resolved spectra along $\Gamma$--H, P--$\Gamma$ and $\Gamma$--N. Dominant peaks are identified after Gaussian smoothing.

The dots in Fig.~\ref{fig:phonons}(b) show these spectral peaks~\cite{Allen2013_unfolding,Ikeda2017_unfolding}, whereas the black curve is obtained from the translationally averaged force constants. These are two complementary references: disorder distributes the plane-wave character over multiple modes, broadening the spectrum and shifting its dominant peaks relative to the averaged-force-constant dispersion~\cite{Elliott1974_disorder,Ghosh2002_ICPA,Kormann2017_phonon}. GE follows the main dispersion trends, but does not reproduce the disorder-induced spectral broadening. In the long-wavelength limit, the full replica response also includes configuration-dependent internal relaxation that is not retained by directly averaging the force constants or by the host.

The random-alloy density of states includes all vibrational modes of the same six relaxed replicas, while the host densities of states are evaluated on a dense wave-vector mesh. All curves are normalized to unit area and smoothed with a Gaussian. Figure~\ref{fig:phonons}(c) shows that the random-alloy density of states is smoother than those of the hosts, with disorder smoothing the van Hove singularities~\cite{VanHove1953_phonon}. Spectra calculated with the actual elemental masses show additional disorder broadening, as in other refractory high-entropy alloys~\cite{Kormann2017_phonon,SM}.

\subsection{Fe--Cr ADP, EAM and Finnis--Sinclair potentials}
\label{sec:eam}

The Fe--Cr ADP of Ref.~\cite{Starikov2022_FeCrH_adp}, tested for Fe$_{80}$Cr$_{20}$ and Fe$_{50}$Cr$_{50}$~\cite{SM}, shows the same pattern as W--Mo--Nb with a larger angular fluctuation term of 50--150~meV/atom. GE reproduces the fixed-position energies and elastic constants to within 0.15~meV/atom and 0.1~GPa, whereas the relaxed elastic constants of the Fe$_{50}$Cr$_{50}$ GE host lie up to 82~GPa (13\%) above those of the relaxed random alloy, the largest absolute relaxation offset found.

For EAM potentials, the angular and fluctuation terms vanish, and the hosts differ only in their treatment of the embedding energy. The mean-field host is then the A-atom introduced in Ref.~\cite{Varvenne2016_aatom}. We tested two Ni--Cu potentials~\cite{Onat2014_CuNi,Zhou2004_eam} and a V--Fe Finnis--Sinclair potential~\cite{Mendelev_VFe}. At fixed positions, GE reproduces the random-alloy energies to within 0.1~meV/atom, elastic constants to within approximately 0.5~GPa and vacancy formation energies to within 1.2~meV across the tested EAM and Finnis--Sinclair alloys~\cite{SM}.

The accuracy of mean-field embedding depends more strongly on the local structure of the embedding functions. The curvature-dependent contribution to its bulk modulus samples $F''$ at the mean site density, whereas Gaussian averaging samples a range of densities. Narrow features in the embedding function can thus affect the mean-field response more strongly, although GE still retains their contribution to the averaged energy.

The three potentials illustrate this sensitivity. For V--Fe, the embedding functions vary smoothly over the density distribution, and mean-field embedding is accurate. For the Onat Ni--Cu potential, a nearby dip in the embedding curvature causes the mean-field bulk modulus to depart from the random-alloy reference as the lattice constant changes, despite close agreement at equilibrium. For the Zhou potential, a curvature discontinuity between analytic pieces of the Cu embedding function produces a substantial underestimate near equilibrium. GE reduces these deviations in both cases~\cite{SM}.

Agreement at one lattice constant does not validate a mean-field average atom. The embedding curvature near the mean site density should be examined as well, and a discrepancy in the bulk modulus despite agreement in the shear constants is a useful diagnostic.

\subsection{Composition maps}
\label{sec:maps}

The host provides an efficient route to mapping properties across a wide composition space. We evaluate the W--Mo--Nb triangle on a composition grid with a spacing of 10~at.\%, giving 66 compositions including the binary edges and pure-element corners. At each point, we relax the GE host to its equilibrium lattice constant, compute its elastic constants, and relax a vacancy and the three real solutes using the protocol of Sec.~\ref{sec:defects}. The solute misfit volumes give the misfit parameter $\delta$ of Sec.~\ref{sec:defects}. Together with the elastic constants, this provides the inputs for solute-strengthening theories of random alloys~\cite{Varvenne2017_solute_strengthening,Maresca2020_bcc_hea}.

\begin{figure*}[!t]
\includegraphics[width=\textwidth]{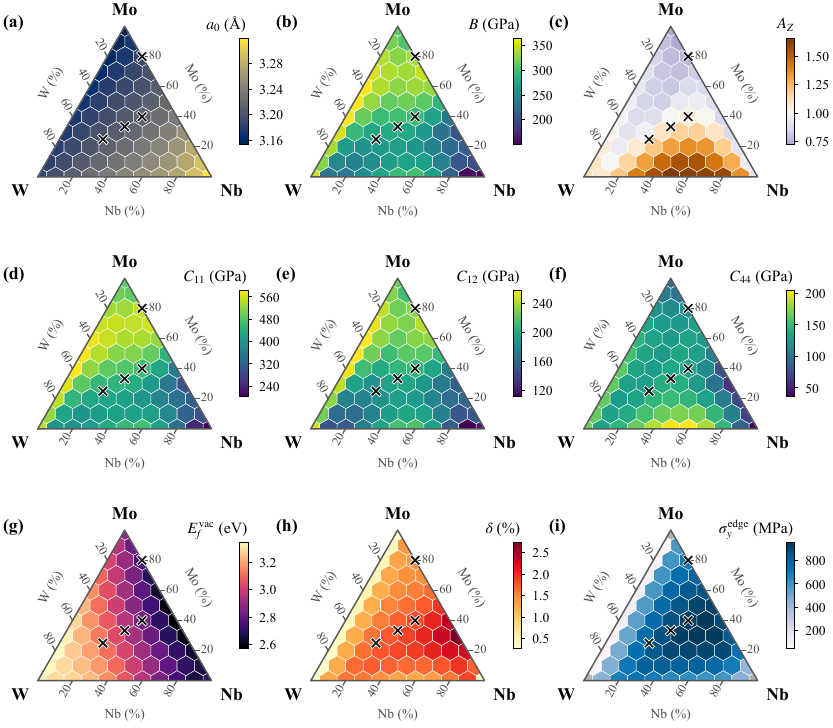}
\caption{GE-host composition maps across the W--Mo--Nb triangle: (a) equilibrium lattice constant, (b) bulk modulus, (c) Zener anisotropy $A_Z=2C_{44}/(C_{11}-C_{12})$, (d)--(f) cubic elastic constants, (g) relaxed vacancy formation energy, (h) solute misfit parameter $\delta$, and (i) predicted edge-dislocation contribution to yield strength at 300~K and $10^{-3}$~s$^{-1}$, with temperature entering only through thermal activation. The pure-element corners, where $\delta=0$, are excluded from (i). Colors give the values at the 66 grid compositions. Crosses mark the four principal benchmark compositions, two of which lie off the grid. Edge ticks indicate Nb, Mo and W contents in at.\% along the bottom, right and left edges, respectively. 
}
\label{fig:maps}
\end{figure*}

Figure~\ref{fig:maps} shows distinct composition trends in the elastic and misfit properties. The misfit parameter is largest in Nb-rich Mo--Nb alloys, with its maximum $\delta=2.8\%$ at Mo$_{30}$Nb$_{70}$, and smallest along the W--Mo edge, where the atomic sizes are similar. The longitudinal elastic constants are largest in W--Mo alloys, whereas $C_{44}$ peaks along the W--Nb edge, producing a marked variation in elastic anisotropy. The enhancement of $C_{44}$ above the pure-element values comes from the parent potential: fixed-position calculations for explicit random W$_{50}$Nb$_{50}$ reproduce the host result, although independent relaxation lowers the random-alloy $C_{44}$ by 14\%, leaving the host 17\% above the relaxed alloy~\cite{SM}.

Using the host elastic constants and misfit volumes in the reduced edge-dislocation theory of Maresca and Curtin~\cite{Maresca2020_bcc_hea} gives the strength map in Fig.~\ref{fig:maps}(i). Pure-element corners, where $\delta=0$, are excluded from the strength calculation. The predicted edge-dislocation contribution is largest in Nb-rich ternaries, with the largest values on the sampled grid, about 950~MPa, near W$_{20}$Mo$_{30}$Nb$_{50}$ and W$_{10}$Mo$_{40}$Nb$_{50}$. It does not follow the misfit maximum because the effective shear modulus of these W-containing alloys (118~GPa) is 1.8 times that of Mo$_{30}$Nb$_{70}$ (67~GPa). Along the W--Mo edge and near the pure-element corners, where the misfit is small, screw dislocations are expected to affect the strength~\cite{Maresca2020_screw,Tahkola2026}, so the low values there do not represent the total yield strength.

At the benchmark compositions, host-derived misfit parameters and strength predictions generally follow those obtained from relaxed random-alloy inputs. Agreement is closest for WMoNb and W$_{50}$Mo$_{25}$Nb$_{25}$, while the host underestimates the 300~K strength by 10\% for W$_{20}$Mo$_{40}$Nb$_{40}$ and by 17\% for Mo$_{80}$Nb$_{20}$. The strength predictions inherit the relaxation differences in both the misfit volumes and elastic constants, with the dependence on $\delta$ amplifying the misfit differences~\cite{SM}. Since the host--alloy differences reach 17\% for individual elastic constants and strengths, composition trends smaller than these differences should not be regarded as resolved by the map. The mapped vacancy formation energies likewise retain the relaxation offsets discussed in Sec.~\ref{sec:defects}. The complete map of 66 compositions, including the host relaxations, elastic constants and relaxed defect calculations, took 18~s of wall time on ten processes, about three CPU minutes.

The parent potential sets the larger uncertainty here. The ADP inputs give 300~K strengths 30--64\% above those from DFT at all four compositions, mostly through the elastic constants. For the strengths and all but one of the elastic constants, the host--alloy differences are smaller than this parent-potential difference, the exception being $C_{11}$ of W$_{50}$Mo$_{25}$Nb$_{25}$, where both are small (7 versus 5~GPa)~\cite{SM}. Keeping the host misfit volumes but replacing the elastic constants by the rule-of-mixtures experimental values customary in applications of the model~\cite{Lee2021}, which lie between DFT and the ADP, brings the predicted strengths to within 4\% of the DFT-input values for three of the four alloys~\cite{SM}.

%==============================================================================
\section{Discussion}
\label{sec:discussion}
%==============================================================================

The examined MF--AE--GE hierarchy distinguishes the angular fluctuation contribution from the approximation of the embedding energy. The fluctuation pair term is essential for both ADPs examined here, as the results show that directly averaging the angular functions, as in MF, which retains the central-species channels but omits the fluctuation term, does not generally provide an adequate average-atom model. Its magnitude depends on the variation of the species-pair functions and should be assessed for each parent potential. Once this contribution is included, the embedding closure is the only approximation in the fixed-position configurational average. Gaussian-averaged embedding improves agreement with the random alloys and is less sensitive than mean-field embedding to local structure in the embedding functions. We therefore recommend GE as the default within the present formulation. AE offers a less expensive alternative, at some cost in accuracy. This recommendation concerns the fixed-position average. After independent relaxation, AE can lie closer to the random alloy than GE where closure and relaxation errors partly cancel, as for the relaxed vacancy formation energy of W$_{50}$Mo$_{25}$Nb$_{25}$ ($+38$ versus $+105$~meV) and the relaxed $C_{11}$ of Fe$_{50}$Cr$_{50}$ ($+75$ versus $+82$~GPa)~\cite{SM}. Such agreement is fortuitous: the same closure errors produce the fixed-position deviations of W$_{50}$Mo$_{25}$Nb$_{25}$ in Table~\ref{tab:bulk} and the nonmonotonic equation of state in Fig.~\ref{fig:eos}, whereas the GE offsets after relaxation are relaxation effects rather than interpolation artifacts. 

Configuration-dependent relaxation is the principal limitation of the homogeneous host in the static comparisons considered here. Its effects depend on the property and composition. For example, lattice constants and solute energies are generally reproduced closely, whereas vacancy formation energies and some elastic constants show larger offsets. These differences do not necessarily indicate inaccurate configurational averaging, as demonstrated by the fixed-position comparisons. Conversely, agreement with a relaxed property can result from compensation between closure and relaxation effects. The relaxed offsets are largest for the two ADPs, whose fluctuation pair terms (36--43~meV/atom in W--Mo--Nb and 50--150~meV/atom in Fe--Cr) far exceed the relaxation energies of 7--17~meV/atom found for the W--Mo--Nb binaries, whereas the EAM and Finnis--Sinclair hosts without such a term show relaxed vacancy offsets below 9~meV~\cite{SM}. Whether the fluctuation term, which represents as a rigid radial pair interaction an energy that explicit configurations can partly relax away, is the origin of these offsets remains to be established. A single host also does not describe distributions of local properties, such as the variation of cross-slip barriers between chemical environments~\cite{Nohring2017_dislocation}. It can nevertheless provide an effective reference and starting configurations for explicit-alloy calculations. Applications to dislocation cores require separate validation, since average EAM potentials have been found to give polarized screw cores in NbMoTaW where DFT gives compact ones~\cite{Hodapp2025}, and are left for future work. More generally, the present demonstrations establish accuracy relative to the parent potential, not the accuracy of that potential for the physical alloy.

The main computational benefit of the A-atom approach lies in avoiding configurational sampling rather than reducing the cost of an individual force evaluation. In fact, in the equiatomic WMoNb benchmark, GE costs approximately three times as much per atom and time step as the stock ADP on the benchmark machine, while AE and MF cost approximately 1.2 times as much. For an EAM potential, the GE host costs approximately six times as much as the stock potential~\cite{SM}. These ratios depend on the implementation, machine and compiler. Nevertheless, one deterministic host calculation can replace many explicit-alloy evaluations. Species-stratified random-alloy sampling estimates give cost ratios of roughly 18--136 for the properties examined here, at a sampling standard error equal to the observed host deviation~\cite{SM}. These ratios are practical heuristics since sampling uncertainty and systematic host error are not interchangeable. The benefit compounds in applications such as composition maps, where extensive sampling would otherwise be repeated at every evaluation point.

Increasing the number of elements introduces no new theoretical approximation, but changes the computational balance. The ADP host evaluates an angular channel for each possible central species, whereas the stock potential evaluates interactions explicitly for the species actually present. The synthetic benchmarks show a growing per-step overhead for the ADP host, while the EAM host with a single density channel has much weaker element-count dependence, and Finnis--Sinclair hosts carry one density channel per central species~\cite{SM}. The sampling effort also depends on whether the target is an alloy average or a species-resolved quantity. Independently of these per-quantity costs, the number of compositions on a fixed-resolution grid grows combinatorially. The host makes such surveys, a recurring need in computational alloy design~\cite{Tahkola2026,ZHANG20261_design}, more accessible by removing the need for configurational sampling at each composition.

The benchmarks presented here concern static properties and harmonic lattice dynamics. As with atomic relaxation, thermal sampling and configurational averaging are distinct operations: molecular dynamics on the averaged energy need not reproduce the average response of random alloys. Energy conservation verifies the consistency of the implemented dynamics, but does not guarantee its accuracy for finite-temperature material properties. Properties such as thermal expansion and high-temperature elastic moduli require separate validation, particularly where force-constant or mass disorder is important~\cite{Kormann2017_phonon}.

The present derivation additionally assumes independent site occupations. Extending it to chemical short-range order requires correlated occupation statistics, as considered in recent local-order average-atom potentials~\cite{Zeller2025_local_order}. Pair probabilities determine the average pair energy and conditional mean densities, but the angular energies and density variances couple two neighbors of a common central atom. Their evaluation generally requires neighbor correlations conditional on the central species, and therefore three-site information. A nonlinear embedding average can depend on still higher-order correlations. Such extensions require additional statistical input instead of a simple change of composition alone. Within the independent-occupation assumption, the formulation accommodates any number of components, and the embedding closures apply equally to EAM and Finnis--Sinclair potentials.

%==============================================================================
\section{Conclusions}
%==============================================================================

We have derived and implemented an average-atom formulation of angular-dependent potentials in which average sites and real atoms coexist in one model. For independent site occupations at fixed atomic positions, the pair and angular energies are averaged exactly, including the pair interaction generated by occupation fluctuations, and the embedding closure is the only approximation. A parameter-free Gaussian-averaged embedding, evaluated in closed form for tabulated potentials, reproduces the fixed-position random-alloy energies to the statistical precision of the reference and the elastic constants to a few tenths of a gigapascal for the W--Mo--Nb and Fe--Cr ADPs, and reduces the sensitivity of EAM average atoms to local structure in the embedding functions.

The benchmarks separate two sources of error. Averaging errors are small and are tested directly at common atomic positions. Configuration-dependent relaxation, which a homogeneous host cannot represent, sets the practical accuracy of the A-atom approach: it is small for lattice constants and solute energies, reaches a tenth of an electronvolt for vacancy formation energies and up to 17\% for individual elastic constants, and is larger for the two ADPs than for the EAM and Finnis--Sinclair potentials. Reference DFT calculations place these host--alloy differences below the deviations of the parent potential from DFT for the predicted strengths and nearly all elastic constants, but comparable to them for lattice constants and misfit volumes, so the parent potential and the relaxation limitation should be assessed together. Real atoms embedded in the host give solute energies, misfit volumes and solute--fault interactions from single calculations, which makes composition-wide maps of strengthening inputs practical within minutes, with their resolution limited by the relaxation offsets. Extensions to chemical short-range order, finite temperature and dislocation cores require additional statistical input or separate validation.
\begin{acknowledgments}
J.K. and T.P. acknowledge support from the Research Council of Finland through the project CryDef (grant No.~362197).
L.L. and A.L. acknowledge support from Business Finland through the project RADIANT (grant No.~438/31/2026).
The authors acknowledge CSC---IT Center for Science, Finland, for computational resources.
\end{acknowledgments}

\section*{Data availability}
The LAMMPS pair style, with example input scripts and a tool that writes the mean-field average atom as an
\texttt{eam/alloy} file for stock LAMMPS, is available at \url{https://github.com/VTT-ProperTune/avgpot}.
The parent potentials are available from the sources cited. The data for the figures and tables are available from the authors upon reasonable request.

\appendix

\section{Average of the angular terms}
\label{app:angular}

We describe the occupation of site $j$ by indicators $\chi_j^Y\in\{0,1\}$ satisfying $\sum_Y\chi_j^Y=1$ and $\langle\chi_j^Y\rangle=p_j^Y$. Since $\chi_j^Y\chi_j^Z=\delta_{YZ}\chi_j^Y$ and different sites are independent, 
\begin{equation} 
    \langle\chi_j^Y\chi_k^Z\rangle = p_j^Yp_k^Z +\delta_{jk} \big(\delta_{YZ}p_j^Y-p_j^Yp_j^Z\big). 
\label{eq:chi} 
\end{equation} 
The second term accounts for the mutually exclusive occupations of a single site. 

All neighbor sums below exclude the central site $i$. Conditional on species $X$ occupying that site, the dipole component is 
\begin{equation} 
    \mu_i^{X\alpha} = \sum_j\sum_Y \chi_j^Y u_{XY}(r_{ij})r_{ij}^\alpha . 
\end{equation} 
The average of its square follows by inserting Eq.~(\ref{eq:chi}):
\begin{align} 
    \big\langle(\mu_i^{X\alpha})^2\big\rangle_X &= \sum_{j,k}\sum_{Y,Z} \langle\chi_j^Y\chi_k^Z\rangle u_{XY}(r_{ij})u_{XZ}(r_{ik}) r_{ij}^\alpha r_{ik}^\alpha \nonumber\\ 
    &= \left( \sum_j\bar u_{X,j}(r_{ij})r_{ij}^\alpha \right)^2 \nonumber\\
    &\quad+ \sum_j\mathrm{Var}_j[u_X](r_{ij}) (r_{ij}^\alpha)^2 .
\end{align} 
The first term is the squared mean dipole. The second contains one occupation-variance contribution per neighbor, giving Eq.~(\ref{eq:musq}). 

The quadrupole terms follow in the same way: 
\begin{align} 
    \big\langle(\lambda_i^{X\alpha\beta})^2\big\rangle_X &= \big(\bar\lambda_i^{X\alpha\beta}\big)^2 \nonumber\\ 
    &\quad+ \sum_j\mathrm{Var}_j[w_X](r_{ij}) (r_{ij}^\alpha r_{ij}^\beta)^2, \\ \big\langle(\nu_i^X)^2\big\rangle_X 
    &= \big(\bar\nu_i^X\big)^2 + \sum_j\mathrm{Var}_j[w_X](r_{ij})r_{ij}^4 . 
\end{align} 
Using $\sum_\alpha(r^\alpha)^2=r^2$ and $\sum_{\alpha,\beta}(r^\alpha r^\beta)^2=r^4$, the fluctuation contribution of neighbor $j$ to the angular energy of a central atom of species $X$ is 
\begin{equation} 
    \frac12\mathrm{Var}_j[u_X](r_{ij})r_{ij}^2 + \frac13\mathrm{Var}_j[w_X](r_{ij})r_{ij}^4 . 
\end{equation} 
The quadrupole coefficient is $\frac13=\frac12-\frac16$. Averaging over the central species with weights $p_i^X$ gives Eq.~(\ref{eq:angavg}). Combining the contributions from both ends of each bond gives the symmetric fluctuation pair potential of Eq.~(\ref{eq:vcorr}). 

For uniformly shuffled replicas with fixed species counts, $\tilde c_Y=N_Y/N$ denotes the realized composition and $\langle\chi_j^Y\chi_k^Z\rangle-\tilde c_Y\tilde c_Z =-\tilde c_Y(\delta_{YZ}-\tilde c_Z)/(N-1)$ for $j\neq k$. Conditioning on the central species also changes the neighbor statistics. These finite-size effects and any difference between nominal and realized composition are assessed in the Supplemental Material~\cite{SM}. Chemical short-range order likewise introduces conditional neighbor correlations, whose angular contributions generally cannot be reduced to a radial pair correction.

\section{Average of the embedding energy} 
\label{app:embedding} 

\emph{Exact average.} 
At fixed atomic positions, the density $\rho_i=\sum_{j\neq i}x_{ij}$ is a sum of independent discrete contributions: $x_{ij}$ takes the value $\rho_Y(r_{ij})$ with probability $p_j^Y$. Its distribution is therefore the convolution 
\begin{equation} 
    P_i=\mathop{*}_{j\neq i}P_{ij}, \qquad P_{ij}(\rho)= \sum_Yp_j^Y\delta\big(\rho-\rho_Y(r_{ij})\big). 
\end{equation} 
For the ADP density considered here, $P_i$ is independent of the central species, and the exact embedding average is 
\begin{equation} 
    \langle F\rangle_i = \sum_Xp_i^X\int P_i(\rho)F_X(\rho)\,d\rho . 
\label{eq:convolution} 
\end{equation} 
For finitely many neighbors, this is a finite weighted sum over the possible density values. For Finnis--Sinclair potentials, the same construction is applied separately to the density distribution conditional on each central species. 

Mean-field embedding is exact when all species have the same density function. If every $F_X$ is globally at most quadratic, the exact average is $F_X(\bar\rho_i)+\frac12F_X''(\bar\rho_i)\tau_i$, so both second-order and Gaussian-averaged embedding are exact. More generally, a formal expansion about the mean gives 
\begin{equation} 
    \langle F_X\rangle_{P_i} \simeq \sum_{n=0}^{\infty} \frac{F_X^{(n)}(\bar\rho_i)}{n!}\,m_{n,i}, 
\label{eq:moments} 
\end{equation} 
where $m_{n,i}=\int(\rho-\bar\rho_i)^nP_i(\rho)\,d\rho$ are the central moments, with $m_{0,i}=1$, $m_{1,i}=0$ and $m_{2,i}=\tau_i$. This expansion is an identity when the Taylor series about $\bar\rho_i$ represents $F_X$ over the density support and permits termwise averaging. These conditions do not generally hold for the piecewise-cubic interpolation used here. The closures are therefore defined directly through their approximating distributions. Since the variance and higher moments are not determined by the mean density, the embedding average is generally not a function of $\bar\rho_i$ alone. 

\emph{Closure error.} 
Let $G_i$ be the normal distribution with the same mean and variance as $P_i$. For either distribution $Q$, we define the upper-tail second moment of the density above $x$,
\begin{equation} 
    \Psi_Q(x)=\frac12\int(\rho-x)_+^2\,dQ(\rho), \qquad (y)_+=\max(y,0), 
\end{equation} 
and write $\Delta\Psi_i=\Psi_{P_i}-\Psi_{G_i}$. For the continuously differentiable piecewise-cubic embedding functions with linear extensions used here, integration by parts gives 
\begin{equation} 
    \langle F\rangle_{P_i}-\langle F\rangle_{G_i} = \int_{\mathbb R}\Delta\Psi_i(x)\,dF''(x). 
\label{eq:closure_error} 
\end{equation} 
The matching mean and variance cancel the quadratic contributions. Here, $dF''$ accounts for continuous curvature changes within each piece and discrete curvature jumps at the knots. 

Equation~(\ref{eq:closure_error}) gives the exact average minus the Gaussian average, whereas reported closure errors use the opposite sign. It also gives the bound 
\begin{align} 
    \left| \langle F\rangle_{P_i}-\langle F\rangle_{G_i} \right| &\le \int_{\mathbb R}|\Delta\Psi_i(x)|\,|dF''(x)| \nonumber\\ 
    &\le \|\Delta\Psi_i\|_\infty\operatorname{TV}(F''), 
\end{align} 
where $\operatorname{TV}(F'')$ is the total variation of the embedding curvature. Thus, the embedding error couples the density-distribution mismatch to variations and jumps in the embedding curvature. The identity and bound apply to each $F_X$ and can then be averaged with weights $p_i^X$. 

For a globally cubic $F$, the closure error reduces to $F'''\kappa_{3,i}/6$, since $\int_{\mathbb R}\Delta\Psi_i(x)\,dx=\kappa_{3,i}/6$, where $\kappa_{3,i}=m_{3,i}$ is the third cumulant, equal to the third central moment, of $P_i$. For general smooth functions, this is only a leading small-fluctuation estimate, and not a general error formula for piecewise-cubic embedding functions, whose third derivative varies between pieces and whose second derivative may jump. 

As the composition approaches a pure element, $\tau_i$ vanishes and the Gaussian average reduces to mean-field embedding, so both closures become exact. Diagnostics for the normality of the site-density distribution are given in the Supplemental Material~\cite{SM}. Numerically converged convolutions for bulk, vacancy-neighbor and surface environments confirm the accuracy of Gaussian-averaged embedding in the systems examined here~\cite{SM}. They also verify Eq.~(\ref{eq:closure_error}), whereas the leading cubic estimate can give an incorrect magnitude or sign.

\bibliographystyle{apsrev4-2}
\bibliography{references}

\end{document}